\documentclass[aps,prd,twocolumn,superscriptaddress,nofootinbib,longbibliography,raggedbottom]{revtex4-2}
\usepackage{graphicx,amsmath,amssymb,xcolor}
\usepackage[colorlinks,allcolors=blue!60!black]{hyperref}

\makeatletter
\renewcommand{\section}{\@startsection{section}{1}{\z@}{0.55cm \@plus.5ex \@minus.2ex}{0.25cm}{\normalfont\small\bfseries\centering}}
\renewcommand{\subsection}{\@startsection{subsection}{2}{\z@}{0.45cm \@plus.5ex \@minus.2ex}{0.2cm}{\normalfont\small\bfseries\centering}}
\makeatother

\newcommand{\nsat}{n_{\rm sat}}
\newcommand{\muB}{\mu_B}
\newcommand{\what}{\hat w}
\newcommand{\shat}{\hat s}

\begin{document}
\setcounter{secnumdepth}{2}
\title{QCD bounds on the pressure in neutron star mergers}

\author{D\'ebora Mroczek}
\affiliation{Department of Physics and Astronomy, FI-20014 University of Turku, Finland}

\begin{abstract}
Neutron star merger simulations rely on models at temperatures ($T$) and baryon densities where QCD cannot be solved directly.
Using thermodynamic stability and causality, we show that lattice and perturbative QCD set lower bounds on the pressure in this regime.
At $T=100$~MeV, the pressure of all nine hadronic models we test is too low to be consistent with lattice QCD, and most models also violate a perturbative bound at high density.
Hence, the models are missing degrees of freedom and/or interactions, which must appear before the bounds are reached to avoid a first-order phase transition.

\end{abstract}
\maketitle
\section{Introduction}

Binary neutron star mergers are sensitive to dense matter at finite temperature ($T$) via the equation of state (EoS).
In simulations, matter at one to a few times nuclear saturation density ($\nsat$) is heated to $T\approx20$--$70$~MeV, with peaks of $70$--$100$~MeV or above at the moment of merger, depending on the EoS and the binary masses~\cite{Perego:2019,Most:2021,Most:2023}.
The thermal part of the EoS influences the evolution of the remnant, its gravitational-wave signal, and its ejecta~\cite{Bauswein:2010,Raithel:2021,Fields:2023,Han:2025}.
However, simulations rely on hadronic models whose free parameters are fixed by the properties of nuclei near $\nsat$ and, in some cases, by observations of cold neutron stars (see, e.g., Refs.~\cite{Steiner:2013,Hempel:2012,Oertel:2017}).
How can we test their extrapolation to the temperatures reached in mergers?

The true EoS is determined by quantum chromodynamics (QCD), but first-principles calculations are not available at these temperatures and baryon chemical potentials ($\muB$)~\cite{Troyer:2005,deForcrand:2009}.
Lattice QCD determines the EoS at $\muB=0$ and, through expansions in $\muB/T$, up to $\muB/T\approx3$--$3.5$ at $T\gtrsim120$~MeV~\cite{Borsanyi:2014,Bazavov:2014,Borsanyi:2021,Borsanyi:2022,Abuali:2025}, while perturbative QCD (pQCD) is reliable at $\muB$ of a few GeV~\cite{Kurkela:2010,Kurkela:2016,Gorda:2021}.
Nonetheless, these calculations constrain the EoS also in regimes where they cannot be performed.
Notably, at $T=0$, thermodynamic stability and causality propagate pQCD results down to neutron star densities~\cite{Kurkela:2014vha,Komoltsev:2022,Gorda:2023}, and this argument was recently extended to finite $T$ along lines of constant entropy per baryon~\cite{Gorda:2026}\footnote{These bounds were derived independently in this work, but appeared first in Ref.~\cite{Gorda:2026}.}.

In this work, we show that thermodynamic stability and causality connect both lattice QCD and pQCD to the conditions reached in mergers through bounds on the pressure.
We test nine models available in the CompOSE database~\cite{Typel:2015,CompOSE:2022} against these bounds, propagating the statistical uncertainty of the lattice results and the renormalization-scale uncertainty of pQCD.
The bounds apply between any two points of the $(T,\muB)$ plane, and not only between points with the same entropy per baryon.
This is essential for the lattice calculations, since lines of constant entropy per baryon would connect it to at most a quarter of the points we test in each model.

We find that the pressure of all nine models is too low to be consistent with lattice QCD at $T=100$~MeV for both isospin-symmetric and neutron-rich matter, a temperature reached in some merger simulations~\cite{Perego:2019,Most:2021}.
Most models also violate the pQCD bound at several times $\nsat$.

How much pressure is missing depends on how far we trust the lattice expansion.
Up to $\muB/T=2.5$, the missing pressure is smaller than that of a free pion gas, which none of the models include, while up to $\muB/T=3.5$ it is several times larger.
Thus, the models lack at least the pressure of thermal mesons, and if the expansion holds up to $\muB/T\approx3.5$, they also lack additional degrees of freedom and/or attractive interactions.
Using a model only where it satisfies the bounds does not avoid the problem, because the model has to make up for the missing pressure above the cut-off.
The closer the cut-off is to a bound, the faster the entropy or baryon density must rise, until only a first-order phase transition is possible.
Thus, the missing physics must appear before the models violate the bounds.

These bounds apply to any EoS, and can be used to guide the construction of finite-temperature models for merger simulations.
To this end, we make available a function that, given the pressure, entropy density, and baryon density of an EoS at any $T$ and $\muB$ for isospin-symmetric matter, returns the fraction of lattice QCD and pQCD realizations that are consistent with that point~\cite{Mroczek:2026code}.

\section{Bounds from stability and causality}

Thermodynamic stability requires the pressure $p(T,\muB)$ to be convex, and causality bounds the speed of sound ($c_s$), $0\le c_s\le1$, in natural units.
Consider a point $b=(T_b,\mu_{B,b})$ where QCD is known, with pressure $p_b$, entropy density $s_b$, and baryon density $n_{B,b}$, and let $x=(T,\muB)$ be any other point, where the EoS we test has pressure $p(x)$, entropy density $s$, and baryon density $n_B$.
The corresponding enthalpy densities are $w_b=s_bT_b+n_{B,b}\mu_{B,b}$ and $w=sT+n_B\muB$.
Together, stability and causality require $\ell_b(x)\le p(x)\le u_b(x)$, with
\begin{align}
\ell_b(x)&=p_b+\frac{(s_bT+n_{B,b}\muB)^2-w_b^2}{2w_b},\label{eq:lower}\\
u_b(x)&=p_b-\frac{(sT_b+n_B\mu_{B,b})^2-w^2}{2w}.\label{eq:upper}
\end{align}
The lower bound combines two statements.
Stability requires $p(x)$ to be at least as high as the lowest pressure on the line of constant $\muB+(s_b/n_{B,b})T$ through $x$.
Causality along the line of constant entropy per baryon through $b$ then limits how low this pressure can be, given its value at $b$.
The upper bound follows from exchanging $x$ and $b$ (see Appendix~\ref{sm:tests}).
The lower bound depends only on QCD, while the upper bound also depends on the entropy and baryon densities of the EoS at $x$.

The strongest constraints come from the boundary of the region where QCD is known.
Taking all boundary points together, the pressure must lie inside the window
\begin{equation}
\max_b\ell_b(x)\le p(x)\le\min_b u_b(x).
\label{eq:window}
\end{equation}
A point is ruled out if its pressure lies outside this window.
When the pressure is too low, $\Delta p_{\min}=\max_b\ell_b(x)-p(x)$ is the minimum missing pressure, which depends on the EoS only through $p(x)$.

Both bounds also hold in the presence of first-order phase transitions.
If $x$ and $b$ have the same entropy per baryon, they reduce to the known bounds from causality~\cite{Komoltsev:2022,Gorda:2026}, and without causality they reduce to the tangent planes of $p$ at $b$ and at $x$ (see Appendix~\ref{sm:limits}).

For the lattice boundary, we use the 4D-TExS EoS~\cite{Abuali:2025,Borsanyi:2021,Borsanyi:2022}, which expands around $\muB=0$, for $T\ge120$~MeV and $\muB/T\le r$.
We take $r=3.5$ unless stated otherwise, and $T=120$~MeV is the lowest temperature at which the expansion coefficients are obtained directly from the lattice.
We propagate the statistical uncertainty with an ensemble of 713 realizations of the boundary.
The error from truncating the expansion is not included, and we vary $r$ between $2.5$ and $3.5$ to assess how our results depend on the reach of the expansion.
For the pQCD boundary, we use the pressure of Ref.~\cite{Kurkela:2016} along the line where its total renormalization-scale variation reaches $40\%$, with 101 values of the scale as realizations.
The construction of both sets of realizations is described in Appendix~\ref{sm:inputs}.
We call a point \emph{suppressed} if at least one realization rules it out and \emph{excluded} if every realization does.

We test nine models from the CompOSE database~\cite{Typel:2015,CompOSE:2022} up to $T=100$~MeV.
Five contain nucleons and nuclei, HS(TM1), HS(DD2), SFHo, SFHx, and STOS(TM1)~\cite{Hempel:2010,Sugahara:1994,Geng:2005,Typel:2010,Moller:1997,Hempel:2012,Steiner:2013,Shen:1998,Shen:1998b}. BHB$\Lambda\phi$ and SFHoY add hyperons~\cite{Banik:2014,Fortin:2018}, DD2Y$\Delta$ adds hyperons and $\Delta$ resonances to the DD2 interaction~\cite{Raduta:2020,Raduta:2021,Raduta:2022}, and CMF describes the baryon octet in a chiral mean-field model~\cite{Dexheimer:2008,Schurhoff:2010,Dexheimer:2015,Dexheimer:2017}.
We compare models and QCD at vanishing strangeness and electric charge chemical potentials, $\mu_S=\mu_Q=0$, which corresponds to isospin-symmetric matter, also in the presence of strangeness~\cite{Yang:2025wop}.
The bounds on this slice are necessary conditions for the full EoS (see Appendix~\ref{sm:charges}), but since matter in mergers is neutron-rich, we also test slices of $\mu_Q=-50$ and $-100$~MeV against the lattice.
We compare only the contributions from strongly interacting matter, without leptons, photons, or neutrinos (see Appendix~\ref{sm:tables}).

\section{Results with merger EOS}

\begin{figure*}[t]
\includegraphics[width=\textwidth]{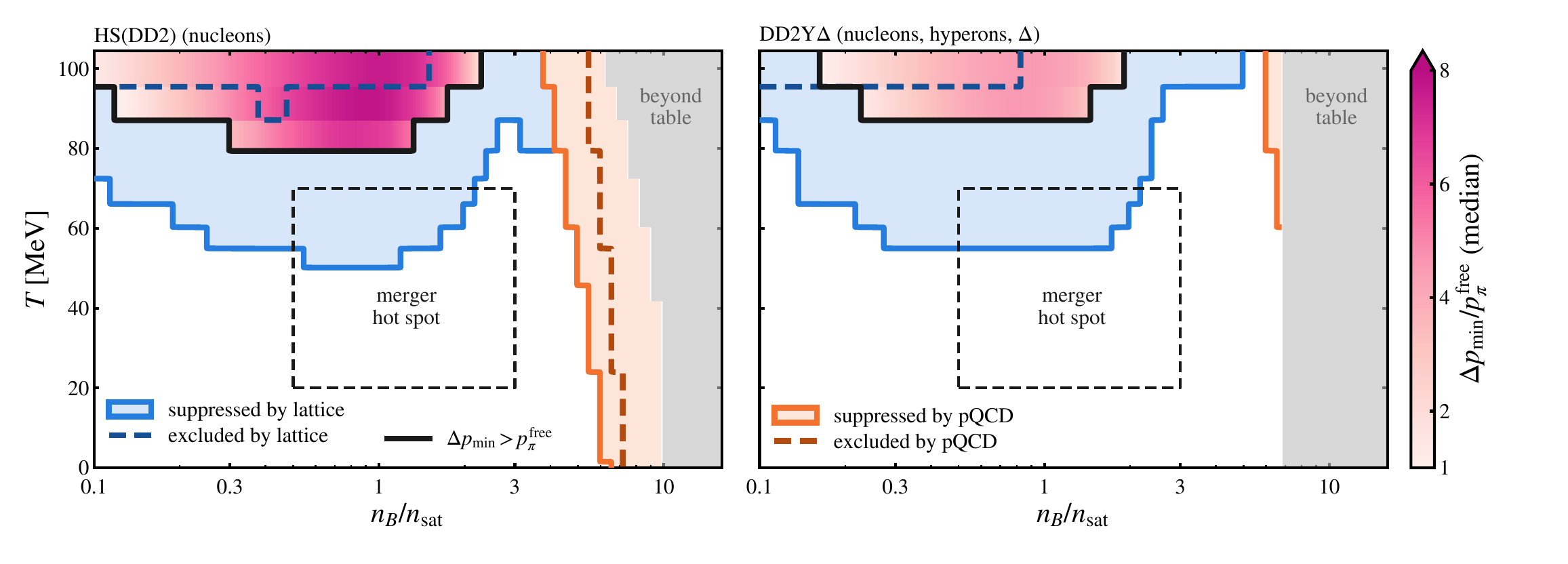}
\caption{Regions where HS(DD2) (left) and DD2Y$\Delta$ (right) violate the bounds from lattice QCD with $\muB/T\le3.5$ (blue) and pQCD (orange).
Shaded regions are ruled out by at least one realization, and dashed lines enclose regions ruled out by every realization.
The color scale shows the median missing pressure, $\Delta p_{\min}$, relative to the pressure of a free pion gas at the same $T$, where it exceeds one and at least $84\%$ of the lattice realizations rule out the point (black line).
The dashed box shows the conditions reached in the post-merger remnant~\cite{Perego:2019,Most:2021,Most:2023}, and the gray region is beyond the range of the model.}
\label{fig:map}
\end{figure*}

We find that the pressure of every model is too low to be consistent with lattice QCD at $T=100$~MeV.
This conclusion does not rely on the expansion, as for eight of the nine models, the lattice pressure and entropy density at $\muB=0$ and $T=120$~MeV are sufficient to rule them out at low density.
Figure~\ref{fig:map} shows where HS(DD2) and DD2Y$\Delta$ violate the bounds. Of the nine models, these two have the largest and smallest missing pressure at $\nsat$, respectively.
We say that a realization rules out a model in a given region if it rules out at least one point of the model there.
Up to $T\approx50$~MeV, no lattice realization rules out any of the models.
Above this temperature, the fraction of realizations that rule out each model grows with $T$, until every realization rules out every model at $T=100$~MeV.
In every case, the model violates the lower bound in Eq.~\eqref{eq:window}, i.e., its pressure is too low.

In simulations, the hottest matter in the post-merger remnant is found at $n_B\approx0.5$--$3\,\nsat$ and $T\approx20$--$70$~MeV~\cite{Perego:2019,Most:2021,Most:2023} (dashed box in Fig.~\ref{fig:map}).
In this region, the models are suppressed but not excluded by the lattice, with $20$--$37\%$ of the realizations ruling out each model by $T=70$~MeV.
These fractions reflect only the statistical uncertainty of the lattice results.
Transient peaks at merger reach $70$--$100$~MeV and above~\cite{Perego:2019,Most:2021}, where this fraction increases until every realization rules out every model.
Results for all nine models are given in Appendix~\ref{sm:alltables}.

\begin{figure}[t]
\includegraphics[width=\columnwidth]{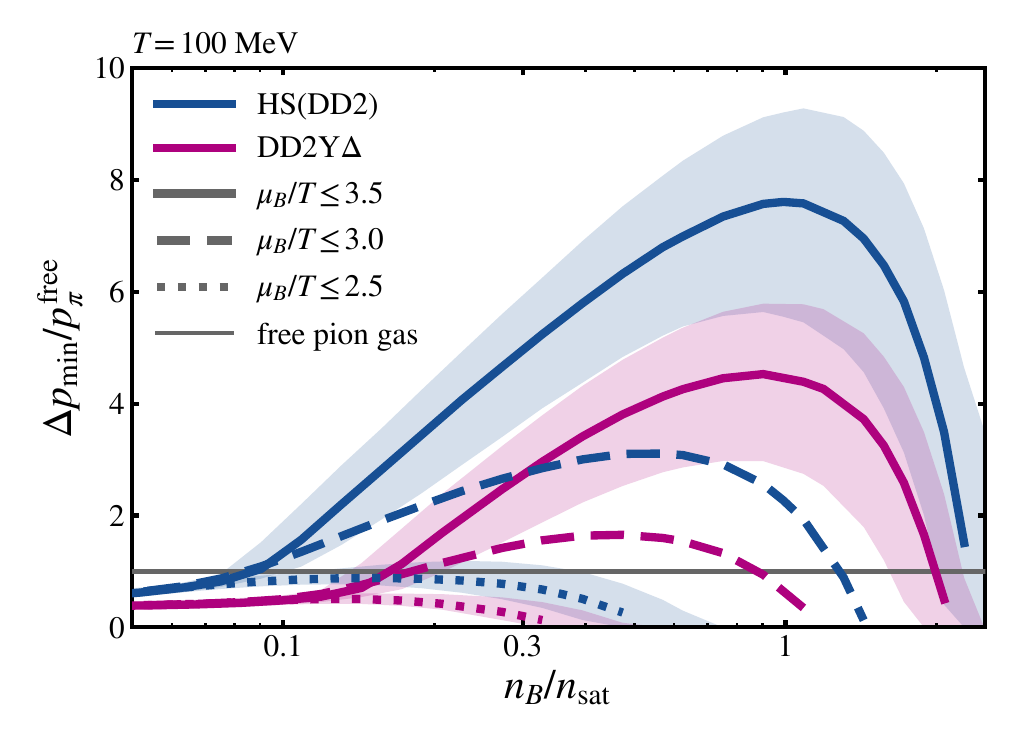}
\caption{Minimum missing pressure at $T=100$~MeV relative to a free pion gas for HS(DD2) (blue) and DD2Y$\Delta$ (magenta), when the lattice expansion is trusted up to $\muB/T=3.5$, $3.0$, and $2.5$.
Lines are the median over lattice realizations, and bands are the 16th--84th percentiles, shown for $r=3.5$ and $r=2.5$.}
\label{fig:reach}
\end{figure}

At $T=100$~MeV, every lattice realization rules out every model for all values of $r$ we consider.
How much pressure is missing, however, depends on how far we trust the lattice expansion, as shown in Fig.~\ref{fig:reach}.
If we trust it up to $\muB/T=2.5$, the missing pressure is at most $0.5$--$0.9$ times that of a free pion gas, depending on the model, and it is confined to $n_B\lesssim0.5\,\nsat$.
In this case, thermal pions, which none of the models include, could account for the deficit.
If we trust it up to $\muB/T=3.5$, the missing pressure reaches $4.5$--$7.6$ times that of a free pion gas and extends to $\approx2\,\nsat$, so pions alone are not sufficient.
The reach of the expansion also determines the temperature at which the first realizations rule out the models, which increases from $T=52.5$--$57.5$~MeV for $\muB/T\le3.5$ to $T\approx90$~MeV for $\muB/T\le2.5$.

The comparison between HS(DD2) and DD2Y$\Delta$ shows how additional degrees of freedom change this picture.
Both models share the same nucleon interaction, so their difference isolates the effect of including more baryons.
For $\muB/T\le3.5$, hyperons and $\Delta$ resonances reduce the missing pressure at $\nsat$ from $21.5$ to $12.6$~MeV\,fm$^{-3}$, but do not remove it.
The remaining deficit must come from other degrees of freedom, such as mesons and heavier resonances, and/or from attractive interactions among hadrons, which raise the pressure at fixed $T$ and $\muB$~\cite{Venugopalan:1992}.

\begin{figure*}[t]
\includegraphics[width=\textwidth]{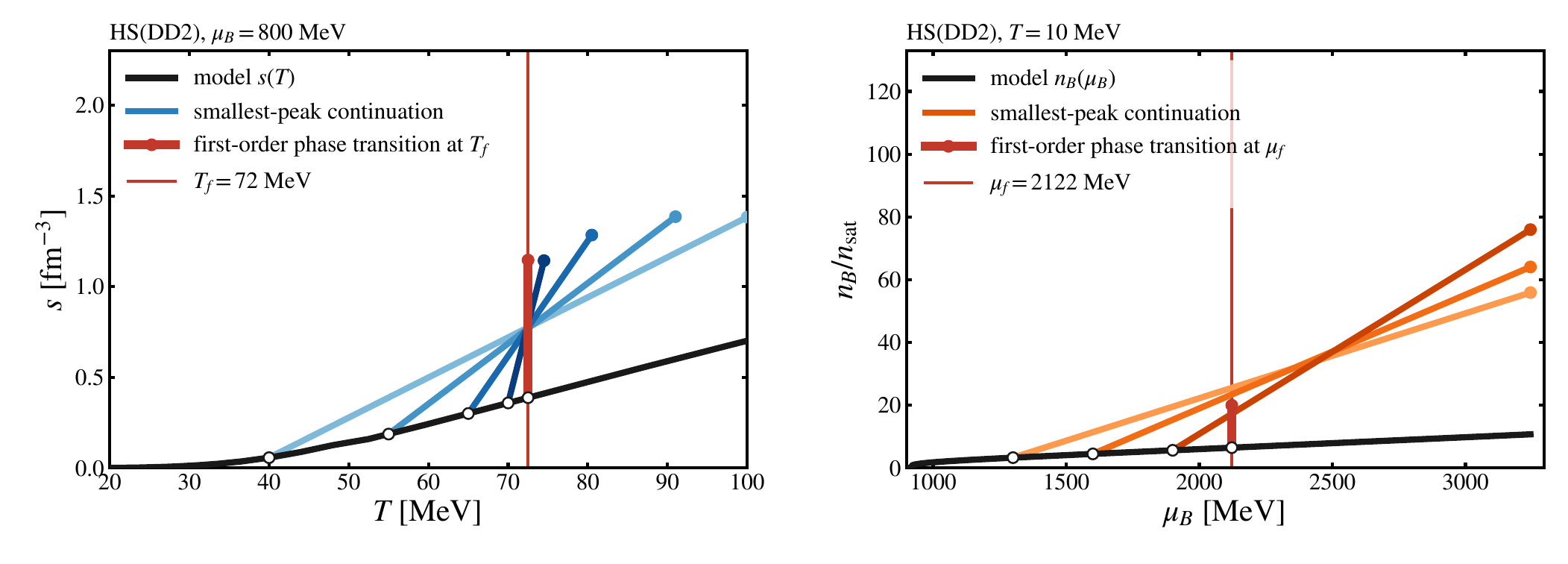}
\caption{Change in the EoS required if HS(DD2) is only used up to a given point (open circles).
Left: entropy density at $\muB=800$~MeV. Right: baryon density at $T=10$~MeV.
Colored lines are the continuations with the smallest peak in $\partial s/\partial T$ and $\partial n_B/\partial\muB$ that satisfy the lattice bound (blue, median for $\muB/T\le3.5$) and the pQCD bound (orange, central scale). Each line ends where the bound is most constraining.
Vertical lines mark where the model violates the bound. Keeping the model up to this point requires a first-order transition (red).}
\label{fig:continuations}
\end{figure*}

These results also hold for neutron-rich matter.
For $\mu_Q=-50$ and $-100$~MeV and $\muB/T\le3.5$, every lattice realization still rules out every model at $T=100$~MeV.
The tension begins at temperatures up to $12$~MeV higher than for $\mu_Q=0$, and the missing pressure at $\nsat$ is $7$--$29\%$ smaller (see Appendix~\ref{sm:muq}).

At high density, the pressure of the models is also too low compared to pQCD.
The tension begins at $4$--$6\,\nsat$ at $T=100$~MeV and at $6$--$15\,\nsat$ at $T=10$~MeV.
BHB$\Lambda\phi$ and DD2Y$\Delta$ are hardly constrained, but only because they end at $\approx7\,\nsat$.
While these densities are above those reached in mergers, lattice QCD and pQCD lead to the same conclusion, i.e., the pressure of the models must grow faster with $T$ and $\muB$ to be consistent with QCD.

\section{How early must the EoS change?}

One could argue that a model should only be used where it satisfies the bounds.
However, the bounds also constrain how the EoS must change before the model violates them.
Consider HS(DD2) at $\muB=800$~MeV, used up to a temperature $T_{\max}$ and replaced above it by any other EoS that satisfies the lattice bound.
Since $s=\partial p/\partial T$, the pressure gained on heating at fixed $\muB$ is the area under the entropy density.
To make up for the missing pressure, the entropy of the new EoS must therefore grow faster than in the model, and the later we depart from the model, the smaller the temperature interval in which this can happen.
For a given $T_{\max}$, the smallest possible peak in $\partial s/\partial T$ is obtained when $s$ rises linearly (see Appendix~\ref{app:continuation}).

Figure~\ref{fig:continuations} (left) shows that the required rise becomes sharper as $T_{\max}$ approaches $T_f=72$~MeV, where the model itself violates the median lattice bound for $\muB/T\le3.5$.
Even if the model is cut off $10$~MeV earlier, $\partial s/\partial T$ must reach a value more than four times larger than anywhere in the model at this $\muB$.
At $T_f$, the pressure of the model is equal to the bound, but its entropy density is smaller than the slope of the bound.
If the entropy density were continuous, the pressure would immediately fall below the bound.
Keeping the model up to $T_f$ therefore requires a first-order phase transition, where the entropy density increases by a factor of three.

Causality makes this limit stricter.
With stability alone, the model could be kept up to $T=74$~MeV, but the pressure would then have to increase from the transition to the lattice boundary at constant energy density, i.e., with an infinite speed of sound.

For DD2Y$\Delta$, which has a larger heat capacity due to its additional baryons, the peak required $10$~MeV below its $T_f=76$~MeV is less than twice the largest value in the model.
In both cases, $T_f$ is reached at $n_B<\nsat$. Keeping these models up to $T_f$ therefore implies that hadronic matter undergoes a first-order transition below saturation density, at temperatures reached in mergers.

The pQCD bound has the same implication for the baryon density.
At $T=10$~MeV, keeping HS(DD2) up to the point where it violates the bound, at $6.5\,\nsat$, requires a strong first-order transition where $n_B$ increases by a factor of three (Fig.~\ref{fig:continuations}, right).
If the model is cut off earlier, $n_B$ can rise continuously, but for cut-offs above $\approx3\,\nsat$ the required peak in $\partial n_B/\partial\muB$ exceeds the largest value in the model.
Such features could signal the onset of deconfined quark matter, but they are not present in the models.
Thus, there is no single temperature or density at which the EoS must change, but the later the change occurs, the sharper it must be.
The first-order transitions in Fig.~\ref{fig:continuations} are not predictions of QCD. They are required only if the model is kept until it reaches the bound, and an EoS that differs from the model earlier can change continuously.

\section{Discussion and Outlook}

We have shown that thermodynamic stability and causality translate lattice QCD and pQCD results into bounds on the pressure at the temperatures and densities reached in neutron star mergers.
None of the nine models we test satisfies these bounds everywhere, and in every case the pressure is too low.
Including more baryons reduces the missing pressure, but does not remove it.
Using a model only where it satisfies the bounds does not remove it either, because the entropy or baryon density must then rise rapidly above the cut-off.
Hence, the models lack at least the pressure of thermal mesons, and the missing physics must appear before the bounds are reached.

The first candidates are thermal mesons, which none of the models include.
At $T=100$~MeV, pions provide most of the mesonic pressure.
If the lattice expansion can only be trusted up to $\muB/T\approx2.5$, thermal pions could be sufficient.
Models that include thermal mesons already exist~\cite{Kumar:2025,Kahangirwe:2026,Steinheimer:2026lnk}, and they can be tested against the same bounds.
If the expansion can be trusted up to $\muB/T\approx3.5$, mesons are not enough, and heavier hadrons and/or attractive interactions among hadrons are needed as well.
The lattice uncertainties we use are statistical only, and an estimate of the truncation error, e.g., from the next coefficient of the expansion, could decide between these two cases.
It would also establish whether the violations extend to the conditions reached in the post-merger remnant.

Reference~\cite{Gorda:2026} also used pQCD to constrain hot neutron star matter, imposing stability and causality along adiabats for $\beta$-equilibrated matter, with HS(DD2) as the low-density input.
Here, we use lattice QCD as a second first-principles input, and we combine stability and causality into bounds that apply between any two points of the $(T,\muB)$ plane, and not only between points with the same entropy per baryon.
This is what allows the lattice to constrain the models at the temperatures reached in mergers, since most of their adiabats never reach the region where lattice results are available.

In the future, the same bounds can be evaluated in $\beta$ equilibrium, with a pQCD calculation that includes the strange quark mass, and extended to densities near saturation with chiral effective field theory~\cite{Keller:2022crb}.
They can also be included in Bayesian inference of the finite-temperature EoS through the function that we make available~\cite{Mroczek:2026code}.

While mergers are dynamical, our results apply to the EoS used as input in simulations, which assumes local thermal equilibrium.
Deviations from weak equilibrium are possible, which change the composition of matter, but the tension with the lattice results persists at $\mu_Q=-50$ and $-100$~MeV.
The bounds also apply when a thermal part is added to a cold EoS, e.g., through an effective thermal index~\cite{Bauswein:2010} or other parametrizations ~\cite{Raithel:2019gws,Raithel:2021,Raithel:2022nab,Mroczek:2024sfp,Gholami:2025yqf}.
Lastly, the temperatures reached in a merger are themselves predictions of the EoS, and current estimates come from simulations with models that were not required to satisfy these bounds~\cite{Perego:2019,Most:2021,Most:2023}.
Simulations with an EoS that satisfies them are needed to quantify the consequences for the remnant, the gravitational-wave signal, and the ejecta.

\begin{acknowledgments}
DM thanks Risto Paatelainen, Jacquelyn Noronha-Hostler, Jorge Noronha, Aleksi Vuorinen, Hosein Gholami, Jan Steinheimer-Froschauer, and the MUSES collaboration for discussions and their comments on the manuscript.
The work has been supported by the European Research Council project ExPertQCD, grant No. 101231521, the Illinois Campus Cluster, a computing resource that is operated by the Illinois Campus Cluster Program (ICCP) in conjunction with the National Center for Supercomputing Applications (NCSA), which is supported by funds from the University of Illinois at Urbana-Champaign.
Software used in this work is supported in part by the National Science Foundation (NSF) within the framework of the MUSES collaboration, under grant number OAC-2103680.
\end{acknowledgments}

\appendix

\section{Derivation of the bounds}\label{sm:tests}

Here, we derive the lower bound in Eq.~\eqref{eq:lower}, and obtain the upper bound in Eq.~\eqref{eq:upper} from it.
As in the main text, $b$ is a point where QCD is known and $x=(T,\muB)$ is any other point.
We denote the entropy per baryon by $\shat=s/n_B$, with $\shat_b=s_b/n_{B,b}$ at $b$.

The idea is to find a point that connects $x$ to $b$, as illustrated in Fig.~\ref{fig:schematic}.
Consider the line of constant $\muB+\shat_bT$ that contains $x$.
The pressure at $x$ cannot be lower than the lowest pressure on this line.
Stability implies that this lowest pressure is reached where the entropy per baryon is the same as at $b$, unless the line starts in the vacuum (see below).
Since the pressure at $b$ is known, causality limits how low the pressure at that point can be, and therefore also how low it can be at $x$.

\subsection{Stability}
\begin{figure}[t]
\includegraphics[width=\columnwidth]{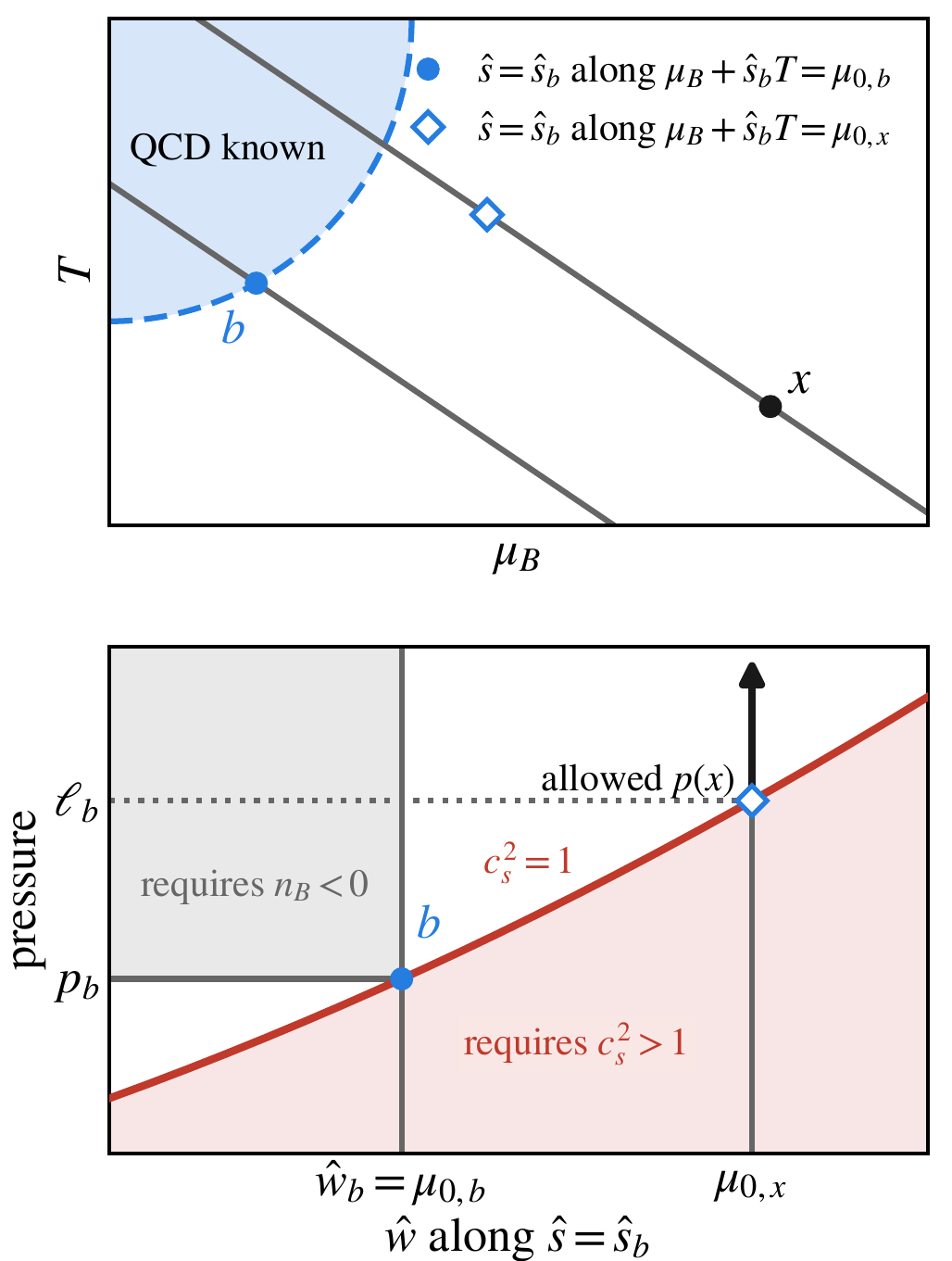}
\caption{Lower bound on the pressure at an arbitrary point $x$, given a point $b$ where QCD is known (schematic).
Top: lines of constant $\mu_0=\muB+\shat_bT$ through $b$ and $x$. On each line, stability requires the pressure to be the smallest at the point where $\shat=\shat_b$. On the line through $b$ this point is $b$ itself (circle), and on the line through $x$ it is the diamond. The position of the diamond along the line is only illustrative, and the bound does not depend on it.
Bottom: pressure at the points where $\shat=\shat_b$, as a function of the enthalpy per baryon, $\what$. The red line is obtained by setting $c_s^2=1$ everywhere, given the values at $b$. Pressures below it cannot be reached from $b$ without $c_s^2>1$ at some $\what$ in between. Because $n_B>0$, the pressure must also increase with $\what$, which excludes the gray region. The value of the red line at $\what=\mu_{0,x}$ is the lower bound $\ell_b(x)$. Lying above it is necessary, but does not guarantee that an EoS is causal.}
\label{fig:schematic}
\end{figure}

First, we use stability to relate $x$ to $\shat_b$.
Consider the straight line $\muB=\mu_0-\shat_bT$ in the $(T,\muB)$ plane, where $\shat_b$ is fixed to its value at $b$ and $\mu_0$ is the baryon chemical potential where the line reaches $T=0$.
Two of these lines are shown in the top panel of Fig.~\ref{fig:schematic}, one through $b$, with $\mu_{0,b}=\mu_{B,b}+\shat_bT_b$, and one through $x$, with $\mu_{0,x}=\muB+\shat_bT$.
Since $dp=s\,dT+n_B\,d\muB$ and $d\muB=-\shat_b\,dT$ on this line, the pressure changes along it as
\begin{equation}
\frac{dp}{dT}=s-\shat_bn_B,
\end{equation}
where $s$ and $n_B$ are the entropy and baryon densities at each point of the line.
This derivative is non-positive at $T=0$, where $s=0$, and positive at $\muB=0$, where $n_B=0$.

Since $p$ is convex in the $(T,\muB)$ plane, it is also convex along any straight line in it.
It therefore has a minimum on this line, and we denote the pressure there by $\tilde p(\mu_0)$.
If there is matter at the $T=0$ end of the line, the minimum is reached where $\shat=\shat_b$.
Although a line of constant entropy per baryon can bend in the $(T,\muB)$ plane, it crosses each of these straight lines at most once, since $p$ would otherwise have two separate minima along the line, which is not possible for a convex function.
If $\mu_0$ is below the onset of nuclear matter at $T=0$, $\mu_{\rm on}\approx923$~MeV, the line starts in the vacuum, where $dp/dT=0$.
Since $p$ is convex, the minimum is then the vacuum itself, with $\tilde p=0$.

On the line through $b$, the minimum is at $b$ itself, so $\tilde p(\mu_{0,b})=p_b$ (circle in Fig.~\ref{fig:schematic}).
On the line through $x$, it is at the point marked by the diamond, and
\begin{equation}
p(x)\ge\tilde p(\mu_{0,x}).
\label{eq:stability}
\end{equation}

\subsection{Causality}
Second, we use causality to bound $\tilde p(\mu_0)$.
Together, the points with $\shat=\shat_b$ form the line of constant entropy per baryon through $b$.
We label the position along it by the enthalpy per baryon, $\what=w/n_B=\muB+\shat T$.
Since $\shat=\shat_b$ on this line, $\what$ is equal to the $\mu_0$ of the straight line that crosses it at that point.
The pressure and energy density $\varepsilon$ change as $d\tilde p=n_B\,d\what$ and $d\varepsilon=\what\,dn_B$, and
\begin{equation}
c_s^2=\frac{d\tilde p}{d\varepsilon}=\frac{n_B\,d\what}{\what\,dn_B}.
\end{equation}
At $\mu_Q=\mu_S=0$, the composition can change along this line, which can only lower $c_s^2$ compared to its value at fixed composition, so causality requires $c_s^2\le1$ here as well (see Appendix~\ref{sm:charges}).
This gives $dn_B/n_B\ge d\what/\what$.
Integrating from $b$, we find that
\begin{equation}
\begin{aligned}
n_B(\what)&\ge n_{B,b}\,\what/\what_b\quad\text{for }\what>\what_b,\\
n_B(\what)&\le n_{B,b}\,\what/\what_b\quad\text{for }\what<\what_b.
\end{aligned}
\end{equation}
For $\mu_0<\mu_{\rm on}$, $\tilde p=0$ and $n_B=0$, which also satisfies the second inequality with $\what$ replaced by $\mu_0$.
The pressure therefore rises at least as fast above $\what_b$, and falls at most as fast below it, as for $n_B=n_{B,b}\,\what/\what_b$, which corresponds to $c_s^2=1$.
In both cases,
\begin{equation}
\begin{aligned}
\tilde p(\what)&=p_b+\int_{\what_b}^{\what}n_B(\what')\,d\what'\\
&\ge p_b+\frac{n_{B,b}}{\what_b}\int_{\what_b}^{\what}\what'\,d\what'\\
&=p_b+\frac{n_{B,b}}{2\what_b}\left(\what^2-\what_b^2\right),
\end{aligned}
\label{eq:causality}
\end{equation}
which is the red line in the bottom panel of Fig.~\ref{fig:schematic}.
Any $c_s^2<1$ along this line gives a higher pressure at the same $\what$, so $c_s^2=1$ corresponds to the lowest pressure that causality allows.
The same holds if this line crosses a first-order phase transition.
In the mixed phase, $n_B$ increases faster with $\what$, or jumps to a larger value at fixed $\what$ if both phases have the same entropy per baryon, as is the case at $T=0$.
Both inequalities for $n_B$ still hold and $\tilde p(\what)$ remains continuous, so the bound does not change.

\subsection{Lower and upper bounds}
Evaluating Eq.~\eqref{eq:causality} at $\what=\mu_{0,x}$ and using Eq.~\eqref{eq:stability}, we find
\begin{equation}
p(x)\ge p_b+\frac{n_{B,b}}{2\what_b}\left(\mu_{0,x}^2-\what_b^2\right).
\end{equation}
Since $n_{B,b}\what_b=w_b$ and $n_{B,b}\mu_{0,x}=s_bT+n_{B,b}\muB$, this is the lower bound $\ell_b(x)$ in Eq.~\eqref{eq:lower}.

The same argument holds with the roles of $x$ and $b$ exchanged.
The pressure at $b$ is then bounded from below by the pressure, entropy density, and baryon density of the EoS at $x$,
\begin{equation}
p_b\ge p(x)+\frac{(sT_b+n_B\mu_{B,b})^2-w^2}{2w},
\end{equation}
and solving for $p(x)$ gives the upper bound $u_b(x)$ in Eq.~\eqref{eq:upper}.

A boundary can rule out a point in two ways, which differ in what it would take to restore consistency.
If the window in Eq.~\eqref{eq:window} is not empty, changing the pressure at $x$ is sufficient to satisfy the bounds.
If it is empty, no pressure satisfies them, and the entropy and/or baryon density must change as well.

Stability and causality alone cannot give a stronger lower bound from $b$, since $\ell_b(x)$, seen as a function of $T$ and $\muB$, is itself a convex pressure with $c_s^2=1$ that reproduces $p_b$, $s_b$, and $n_{B,b}$ at $b$.

\subsection{Bounds from stability or causality alone}\label{sm:limits}
If only one of the two conditions is used, Eqs.~\eqref{eq:lower} and \eqref{eq:upper} reduce to the known bounds from stability or from causality alone.

Without causality, $n_B$ can increase arbitrarily slowly with $\what$, but stability still requires that it does not decrease.
Using $n_B(\what)\ge n_{B,b}$ for $\what>\what_b$ and $n_B(\what)\le n_{B,b}$ for $\what<\what_b$ in Eq.~\eqref{eq:causality}, we find $\tilde p(\what)\ge p_b+n_{B,b}(\what-\what_b)$.
At $\what=\mu_{0,x}$, this is the tangent plane of $p$ at $b$,
\begin{equation}
p(x)\ge p_b+s_b(T-T_b)+n_{B,b}(\muB-\mu_{B,b}).
\end{equation}
The lower bound in Eq.~\eqref{eq:lower} can be written as this plane plus a term that is never negative,
\begin{equation}
\begin{aligned}
\ell_b(x)=\;&p_b+s_b(T-T_b)+n_{B,b}(\muB-\mu_{B,b})\\
&+\frac{\left[s_b(T-T_b)+n_{B,b}(\muB-\mu_{B,b})\right]^2}{2w_b},
\end{aligned}
\end{equation}
so causality can only make the bound stronger.

Without stability, we can only compare points with the same entropy per baryon.
If $\shat=\shat_b$ at $x$, then $x$ lies on the line of constant entropy per baryon through $b$, and the first step is not needed.
In this case, $\mu_{0,x}$ is the enthalpy per baryon at $x$, $\what=w/n_B$, and Eqs.~\eqref{eq:lower} and \eqref{eq:upper} become
\begin{equation}
p_b+\frac{n_{B,b}}{2\what_b}\left(\what^2-\what_b^2\right)\le p(x)\le p_b+\frac{n_B}{2\what}\left(\what^2-\what_b^2\right),
\end{equation}
which are the known bounds from causality at $T=0$, where $\muB$ plays the role of $\what$~\cite{Komoltsev:2022}, recently extended to finite $T$ in Ref.~\cite{Gorda:2026}.

\subsection{Multiple conserved charges}\label{sm:charges}
QCD conserves baryon number, electric charge, and strangeness, so the pressure is in general a function of $T$ and $\mu_i$, with $i=B,Q,S$, and
\begin{equation}
dp=s\,dT+\sum_i n_i\,d\mu_i.
\end{equation}
The derivation above can be repeated with all three chemical potentials.
We denote the charge and strangeness per baryon by $Y_Q=n_Q/n_B$ and $Y_S=n_S/n_B$.

First, stability requires $p$ to be convex in $(T,\muB,\mu_Q,\mu_S)$.
The line of constant $\mu_0$ is replaced by the surface where
\begin{equation}
\mu_0=\shat_bT+\muB+Y_{Q,b}\,\mu_Q+Y_{S,b}\,\mu_S
\label{eq:mu0_BQS}
\end{equation}
is constant, with $\shat_b$, $Y_{Q,b}$, and $Y_{S,b}$ fixed to their values at $b$, so that $\mu_0$ is the value of $\muB$ where $T=\mu_Q=\mu_S=0$.
The pressure has a minimum on this surface, which is reached where the changes of $p$ and $\mu_0$ are proportional to each other, $dp=n_B\,d\mu_0$.
Unless the minimum is the vacuum, this requires $\shat=\shat_b$, $Y_Q=Y_{Q,b}$, and $Y_S=Y_{S,b}$, i.e., the point has the same entropy, charge, and strangeness per baryon as $b$.
Denoting the pressure at this point by $\tilde p(\mu_0)$, we again have $\tilde p(\mu_{0,b})=p_b$ and $p(x)\ge\tilde p(\mu_{0,x})$.

Second, the points with $\shat=\shat_b$, $Y_Q=Y_{Q,b}$, and $Y_S=Y_{S,b}$ form a line through $b$, along which matter is compressed at constant entropy and composition.
On this line, the enthalpy per baryon, $\what=\shat T+\muB+Y_Q\,\mu_Q+Y_S\,\mu_S$, is again equal to $\mu_0$.
The pressure and energy density change as $d\tilde p=n_B\,d\what$ and $d\varepsilon=T\,ds+\sum_i\mu_i\,dn_i=\what\,dn_B$, so that
\begin{equation}
c_s^2=\frac{n_B\,d\what}{\what\,dn_B},
\end{equation}
as before.
Requiring $c_s^2\le1$ therefore leads to the same bound on $\tilde p(\what)$, Eq.~\eqref{eq:causality}.

Multiplying $\mu_0$ by $n_{B,b}$, the bounds can be written in terms of the enthalpy densities $w_b=s_bT_b+\sum_in_{i,b}\,\mu_{i,b}$ and $w=sT+\sum_in_i\,\mu_i$,
\begin{align}
\ell_b(x)&=p_b+\frac{\big(s_bT+\sum_in_{i,b}\,\mu_i\big)^2-w_b^2}{2w_b},\label{eq:lower_BQS}\\
u_b(x)&=p_b-\frac{\big(sT_b+\sum_in_i\,\mu_{i,b}\big)^2-w^2}{2w},\label{eq:upper_BQS}
\end{align}
where the upper bound again follows from exchanging $x$ and $b$.
These expressions do not require $n_{B,b}\neq0$. If $n_{B,b}$ vanishes, the same derivation holds with the densities normalized by $s$ instead of $n_B$.

Equations~\eqref{eq:lower_BQS} and \eqref{eq:upper_BQS} apply between any two points, also if their compositions are different.
For $\mu_Q=\mu_S=0$ at both points, the additional terms vanish and we recover Eqs.~\eqref{eq:lower} and \eqref{eq:upper}, although $Y_Q$ and $Y_S$ are in general different at $x$ and $b$.
For slices of fixed $\mu_Q$ with $\mu_S=0$, only the terms $\mu_Qn_{Q,b}$ and $\mu_Qn_Q$ are added, and $n_S$ does not enter.

\section{Uncertainty estimation along QCD boundaries}\label{sm:inputs}

\subsection{Lattice QCD}
In this work, we consider the lattice reference to be the boundary of the region where $T_{\min}\le T$, $\muB\le rT$, and $\muB\le\mu_{B,\max}$, with $T_{\min}=120$~MeV, $\mu_{B,\max}=700$~MeV, and $r=2.5$, $3.0$, or $3.5$.
Along this boundary, we evaluate the 4D-TExS EoS~\cite{Abuali:2025,Borsanyi:2021,Borsanyi:2022}.
Its inputs are the pressure and entropy density at $\muB=0$~\cite{Borsanyi:2014} and the continuum estimates of $\chi_2^B$, $\chi_4^B$, and $d\chi_2^B/dT$~\cite{Abuali:2025}, each given as $N=48$ jackknife samples.

The jackknife samples cannot be used as realizations directly, because their spread is smaller than the statistical error by a factor of $\sqrt{N-1}\approx6.9$.
Instead, we construct individual realizations as
\begin{equation}
f^{(m)}(T)=\bar f(T)+\sqrt{\tfrac{N-1}{N}}\,\sum_{k=1}^{N} g_k^{(m)}\big[f_k(T)-\bar f(T)\big],
\end{equation}
where $f_k$ are the jackknife samples, $\bar f$ is their mean, and the Gaussian weights $g_k^{(m)}$ are drawn once per realization and used at every temperature, so that each realization is a smooth, correlated function of $T$.
We use one set of weights for the pressure and entropy at $\muB=0$, and an independent set for the susceptibilities.
We generate 960 realizations and reject those that are not convex along their own boundary.
This removes zero realizations at $r=2.5$, 7 at $r=3.0$, and 247 at $r=3.5$, leaving 960, 953, and 713, respectively.
All rejected realizations violate convexity at $T=121$--$129$~MeV and the largest $\muB/T$.
When causality is also imposed, $112$ of the remaining $713$ realizations violate the bound in Eq.~\eqref{eq:lower} along their own boundary, but only by less than $0.1\%$ of the pressure, and we keep them.
The inputs are matched to a hadron resonance gas only below $T\approx116$~MeV, so this matching does not enter our bounds.

\subsection{Perturbative QCD}
We use the pressure of Ref.~\cite{Kurkela:2016} with $\bar\Lambda_{\overline{\rm MS}}=378$~MeV and the renormalization scale $\bar\Lambda=X\sqrt{(0.7227\cdot4\pi T)^2+(2\muB/3)^2}$, which interpolates between the standard choices at high temperature and at $T=0$~\cite{Kurkela:2010}.

This calculation assumes three flavors of massless quarks (up, down, and strange), and we evaluate it at equal quark chemical potentials, $\mu_u=\mu_d=\mu_s=\muB/3$.
Since $\mu_u=\muB/3+2\mu_Q/3$, $\mu_d=\muB/3-\mu_Q/3$, and $\mu_s=\muB/3-\mu_Q/3-\mu_S$, this corresponds to $\mu_Q=\mu_S=0$, the same isospin-symmetric slice on which we evaluate the lattice EoS and the models.
Up and down quarks then have equal densities, independently of the strange quark mass.

The boundary is the line where the total scale variation, $[p(X=2)-p(X=1/2)]/p(X=1)$, reaches $40\%$, which we find by decreasing $\muB$ at fixed $T$ in steps of $5$~MeV.
It runs from $\muB=3260$~MeV at $T=1$~MeV to $\muB=120$~MeV at $T=432$~MeV.
Along this line, we evaluate $p$, $s$, and $n_B$ for 101 values of $X$, spaced logarithmically in $[1/2,2]$, and each value of $X$ defines one realization.
For the 25 values with $X\le0.70$, points along the boundary violate the bounds among themselves.
Removing these realizations does not change which points are ruled out by at least one realization, so we kept them in the analysis.

\subsection{Compatibility with a boundary}
Each boundary is represented by $K$ realizations, where each realization is a complete EoS along the boundary.
A point $i$ of a model passes realization $k$, $\pi_{ik}=1$, if its pressure lies inside the window in Eq.~\eqref{eq:window} for that realization, and $\pi_{ik}=0$ otherwise.
All inequalities are evaluated with a tolerance of $10^{-6}$.
The fraction of realizations that a point is consistent with is
\begin{equation}
L_i=\frac1K\sum_k\pi_{ik}.
\end{equation}
A point is suppressed if $L_i<1$ and excluded if $L_i=0$.
This is the function that we make available~\cite{Mroczek:2026code}. Note that $L_i$ is not the probability that a model is correct.

\begin{figure*}[t]
\centering
\includegraphics[width=\textwidth]{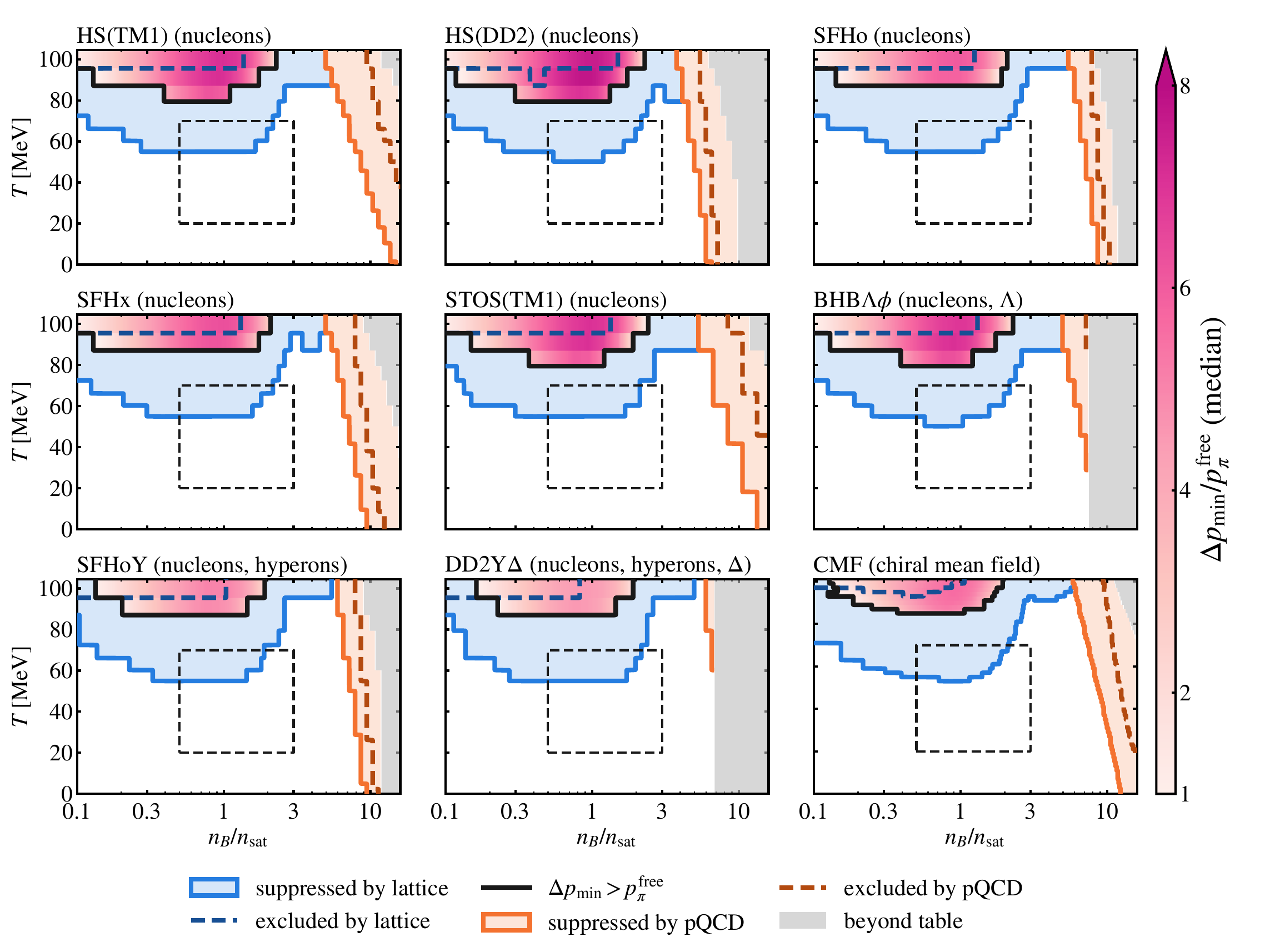}
\caption{As Fig.~\ref{fig:map}, for each of the nine models. Rows, left to right: HS(TM1), HS(DD2), SFHo; SFHx, STOS(TM1), BHB$\Lambda\phi$; SFHoY, DD2Y$\Delta$, CMF.}
\label{fig:alltables}
\end{figure*}

\section{Preparation of the models}\label{sm:tables}
We use the CompOSE tables that contain only the contributions from strongly interacting matter~\cite{Typel:2015,CompOSE:2022}, given on grids of temperature, baryon density, and charge fraction $Y_Q$.
The DD2Y$\Delta$ table includes electrons, positrons, and photons, which we subtract as ideal gases.
None of the tables include neutrinos.
At each $T$ and $n_B$, we interpolate in $Y_Q$ to the point where the charge chemical potential of the model equals the chosen $\mu_Q$.
We drop the few points where this solution is not unique.
In the liquid-gas region, and wherever an isotherm is not monotonic in $\muB$, we keep the branch with the highest pressure at each $\muB$, which is equivalent to a Maxwell construction.
After these steps, we check that the Euler relation $\varepsilon+p=Ts+\muB n_B+\mu_Qn_Q$ holds. For nearly all points, the relation holds to within $\sim10^{-4}$, except for the CMF model, where we found a small region at $T\lesssim45$~MeV where the relation only holds to $0.1$--$2\%$. None of these points fail the lattice test, and they make up less than $7\%$ of the points where the CMF model fails the pQCD test, so they do not impact our results.

We then sample each model every $20$~MeV in $\muB$ on its own temperature grid up to $T=100$~MeV.
The tests use all densities in the table outside of the lattice and pQCD regions.

For slices of $\mu_Q=-50$ and $-100$~MeV, we evaluate the lattice realizations on the same slice and use the same 713 realizations as for $\mu_Q=0$.
We test them with the bounds in Eqs.~\eqref{eq:lower_BQS} and \eqref{eq:upper_BQS}, where the lattice realizations and the models provide $n_{Q,b}$ and $n_Q$, respectively.
We do not consider $|\mu_Q|>100$~MeV, which approaches the pion mass, because the lattice expansion does not describe the pion-condensed phase at low temperature.
We do not test these slices against pQCD.

\begin{table*}[t]
\caption{Lattice test of the nine models on the slice $\mu_Q=\mu_S=0$, for $T\le100$~MeV and all densities, with $\muB/T\le3.5$. Fractions are of the tested points of each model, sampled every $20$~MeV in $\muB$ on the model's own temperature grid, and therefore depend on the grid and on the density range. Suppressed (excluded) points are ruled out by at least one realization (every realization). Every failure is a violation of the lower bound, Eq.~\eqref{eq:lower}. $T_{\rm first}$: lowest temperature of the grid where a point is suppressed. $\Delta p_{\min}$: minimum missing pressure at $T=100$~MeV and $n_B\simeq\nsat$, median and 16th--84th percentiles over realizations.}
\label{tab:summary}
\begin{ruledtabular}
\begin{tabular}{lcccc}
Model & Suppressed & Excluded & $T_{\rm first}$ & $\Delta p_{\min}$ (MeV\,fm$^{-3}$)\\
 & (\%) & (\%) & (MeV) & median [68\%]\\
\hline
HS(TM1)          & 5.1 & 1.3 & 57.5 & 20.2 [14.6, 24.5]\\
HS(DD2)          & 7.9 & 1.9 & 52.5 & 21.5 [15.7, 26.1]\\
SFHo             & 6.1 & 1.7 & 57.5 & 17.1 [12.3, 21.1]\\
SFHx             & 5.7 & 1.6 & 57.5 & 17.8 [12.5, 22.1]\\
STOS(TM1)        & 6.9 & 2.1 & 57.5 & 20.1 [14.6, 24.5]\\
BHB$\Lambda\phi$ & 8.0 & 2.0 & 52.5 & 19.6 [14.0, 24.1]\\
SFHoY            & 5.8 & 1.6 & 57.5 & 14.2 [9.4, 18.2]\\
DD2Y$\Delta$     & 7.6 & 2.0 & 57.5 & 12.6 [8.1, 16.4]\\
CMF              & 9.7 & 0.6 & 54.0 & 15.7 [10.6, 19.8]\\
\end{tabular}
\end{ruledtabular}
\end{table*}

\begin{table*}[t]
\caption{pQCD test of the nine models on the slice $\mu_Q=\mu_S=0$, for $T\le100$~MeV and all densities, against the pQCD boundary ($40\%$ scale-variation band, 101 values of $X\in[1/2,2]$). $n_{\max}$: largest density of the model at $T\le100$~MeV, and largest density among the tested points; points beyond it lie inside the pQCD region. Fractions are of the tested points, sampled every $20$~MeV in $\muB$ on the model's own grid, and therefore depend on the grid and on the density range. Suppressed (excluded) points are ruled out by at least one $X$ (every $X$). Every point that is ruled out violates the lower bound, Eq.~\eqref{eq:lower}. $\Delta p_{\min}$: minimum missing pressure at $T=10$~MeV and the largest tested density, for $X=1$, with the range over all $X$ in brackets.}
\label{tab:summary_pqcd}
\begin{ruledtabular}
\begin{tabular}{lccccc}
Model & \multicolumn{2}{c}{$n_{\max}/\nsat$} & Suppressed & Excluded & $\Delta p_{\min}$\\
 & model & tested & (\%) & (\%) & (GeV\,fm$^{-3}$)\\
\hline
HS(TM1)          & 62.5 & 36.0 & 25.5 &  7.7 & 3.6 [1.0, 4.6]\\
HS(DD2)          & 62.5 &  9.9 & 19.2 & 13.5 & 4.7 [2.4, 5.6]\\
SFHo             & 11.9 & 11.9 & 14.0 &  7.3 & 5.3 [2.7, 6.3]\\
SFHx             & 62.5 & 17.2 & 21.8 & 12.9 & 4.6 [2.0, 5.5]\\
STOS(TM1)        & 37.6 & 37.6 & 22.0 &  6.7 & 2.3 [0.1, 3.1]$^a$\\
BHB$\Lambda\phi$ &  7.5 &  7.5 &  1.7 &  0.1 & 0\\
SFHoY            & 11.9 & 11.9 & 12.2 &  5.7 & 2.7 [1.0, 3.5]\\
DD2Y$\Delta$     &  6.9 &  6.9 &  0.5 &  0.0 & 0\\
CMF              & 18.8 & 18.7 & 44.8 & 22.3 & 2.1 [0.4, 2.9]\\
\end{tabular}
\end{ruledtabular}
\begin{flushleft}\footnotesize $^a$ At $29.9\,\nsat$, the largest tested density at $T=10$~MeV.\end{flushleft}
\end{table*}

\begin{figure*}[t]
\includegraphics[width=\textwidth]{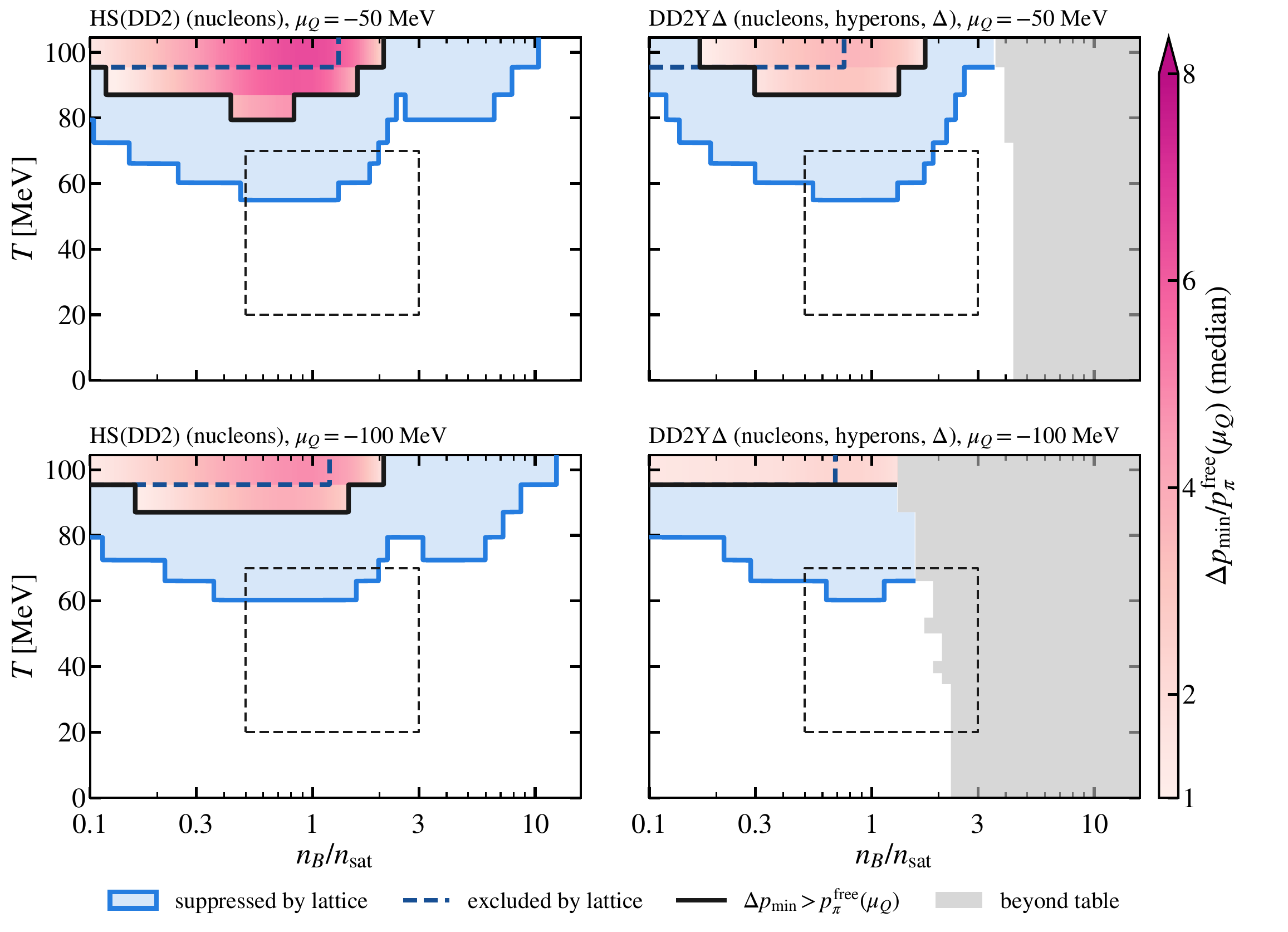}
\caption{As Fig.~\ref{fig:map}, on slices of fixed charge chemical potential $\mu_Q=-50$ (top) and $-100$~MeV (bottom), for HS(DD2) and DD2Y$\Delta$. Each model is evaluated on the slice by interpolating in its charge fraction to the point where its hadronic charge chemical potential equals $\mu_Q$. The lattice realizations are evaluated on the same slice, restricted to the 713 realizations of Fig.~\ref{fig:map}. The models are only tested against the lattice. The color and black line compare the median missing pressure with a free $\pi^0,\pi^\pm$ gas at the same $T$ and $\mu_Q$, where at least $84\%$ of the realizations exclude the point. Gray: beyond the range of the model on this slice, including its charge fractions. The dashed box is as in Fig.~\ref{fig:map}.}
\label{fig:muq}
\end{figure*}

\section{Results for all nine models}\label{sm:alltables}

Figure~\ref{fig:alltables} shows the equivalent of Fig.~\ref{fig:map} for all nine models considered in this study, and Tables~\ref{tab:summary} and \ref{tab:summary_pqcd} summarize how they perform against the lattice and pQCD bounds.

Against the lattice, $5$--$10\%$ of the points of every model are suppressed, and $0.6$--$2\%$ are excluded.
Since the bounds connect points with different entropy per baryon, they apply to every point.
Lines of constant entropy per baryon would only connect a minority of points to the lattice, between $0.2\%$ (CMF) and $25\%$ (STOS(TM1)) for at least one realization.
Along the lattice boundary, the entropy per baryon is $\shat\gtrsim10$ (the minimum, reached at the largest $\muB/T$, is $7.6$--$12.2$ across realizations for $\muB/T\le3.5$), whereas the models have $\shat\lesssim6$ for $n_B\ge0.5\,\nsat$ and $T\le100$~MeV.

Against pQCD, BHB$\Lambda\phi$ and DD2Y$\Delta$ are hardly constrained, but only because they end at $7.5$ and $6.9\,\nsat$, respectively.
For the other seven models, $6$--$22\%$ of the points are excluded.
Their missing pressure grows with density and, for most of them, is comparable to or larger than the pressure of the model at $T=10$~MeV and the largest tested density.

\subsection{Quark matter}
In addition to the nine models, we tested quark matter in the renormalization-group-consistent NJL model of Refs.~\cite{Gholami:2024,Gholami:2024b} against pQCD, at $\mu_Q=\mu_S=0$ and for $n_B=2$--$10\,\nsat$.
We used the parameter set RG-NJL1 of Ref.~\cite{Gholami:2024b}, with diquark and vector couplings $\eta_D=1.45$ and $\eta_V=0.7$, which includes two-flavor superconducting and color-flavor-locked phases.
At $T=10$~MeV, the first realizations rule out the model only above $9.6\,\nsat$, whereas HS(DD2), SFHo, SFHx, and SFHoY violate the pQCD bound already at $6$--$9\,\nsat$.
HS(TM1), STOS(TM1), and CMF do not violate it below $10\,\nsat$ at this temperature.
At $T=50$~MeV, the first realizations rule out the NJL model at $6.1\,\nsat$, and it is excluded near $10\,\nsat$. At $T=100$~MeV, it is excluded above $7.6\,\nsat$.
As for the hadronic models, every failure is a violation of the lower bound.

\begin{figure*}[t]
\includegraphics[width=\textwidth]{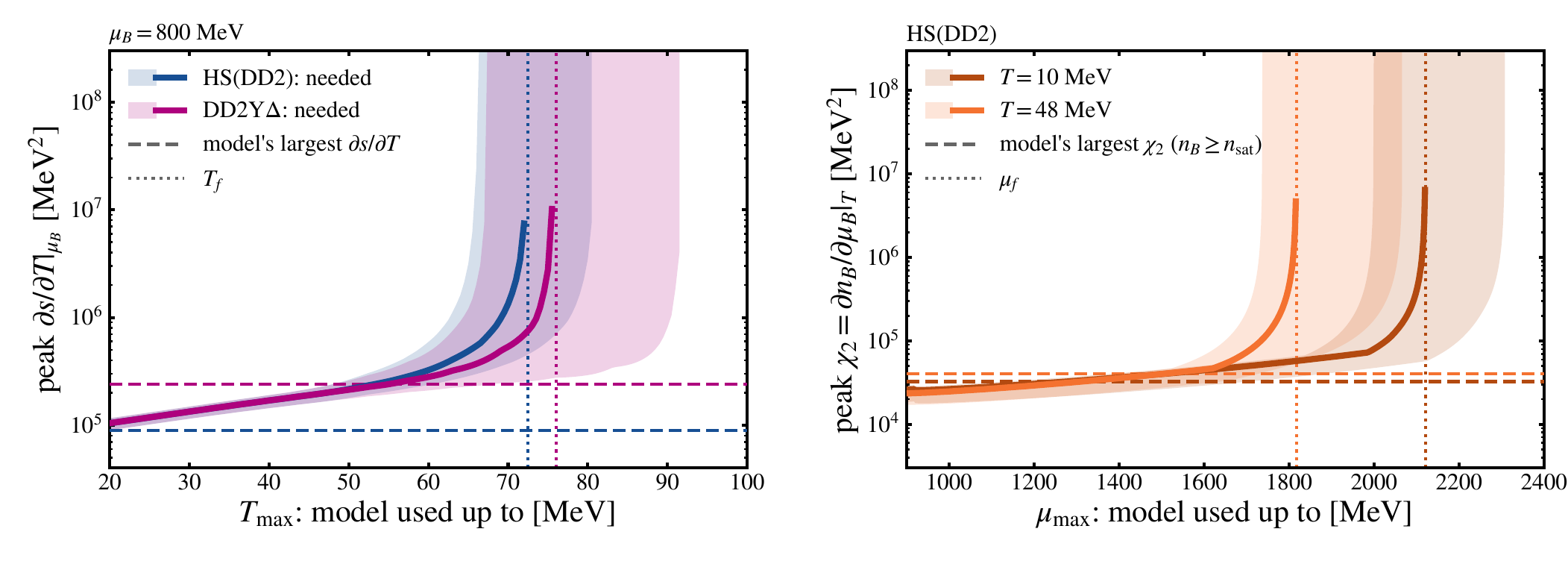}
\caption{Smallest possible peak in $\partial s/\partial T$ at $\muB=800$~MeV required by the lattice bound with $\muB/T\le3.5$ (left) and in $\chi_2=\partial n_B/\partial\muB$ at fixed $T$ required by the pQCD bound (right), as a function of the point up to which the model is used.
Solid lines use the median lattice realization and the central pQCD scale. Bands are the 16th--84th percentiles of the lattice realizations and the full range of $X$.
Dashed lines are the largest values reached in each model, and dotted lines mark where the model violates the bound.
DD2Y$\Delta$ is not shown on the right because it ends at $6.9\,\nsat$.}
\label{fig:peak}
\end{figure*}

\section{Neutron-rich matter}\label{sm:muq}

Figure~\ref{fig:muq} shows the equivalent of Fig.~\ref{fig:map} for slices of $\mu_Q=-50$ and $-100$~MeV, where the nucleonic models have charge fractions down to $Y_Q\approx0.2$.
We test these slices with the bounds in Eqs.~\eqref{eq:lower_BQS} and \eqref{eq:upper_BQS}, which include the contribution of $\mu_Qn_Q$ to the enthalpy densities.
For $\muB/T\le3.5$, the first realizations rule out the models at $T=57.5$--$63$~MeV for $\mu_Q=-50$~MeV and at $63$--$69$~MeV for $-100$~MeV, compared to $52.5$--$57.5$~MeV for $\mu_Q=0$.
As in isospin-symmetric matter, every failure is a violation of the lower bound.

\section{Smallest-peak continuation}
\label{app:continuation}

We derive the smallest-peak continuations shown in Fig.~\ref{fig:continuations}. Consider a line in the $(T,\muB)$ plane along which one variable $y$ changes and the other is held fixed: $y=T$ at fixed $\muB$ (lattice case) or $y=\muB$ at fixed $T$ (pQCD case). Let $q=\partial p/\partial y$ be the conjugate density, $q=s$ or $q=n_B$, and $q'=\partial q/\partial y$ the corresponding susceptibility, $\partial s/\partial T|_{\muB}$ or $\chi_2=\partial n_B/\partial\muB|_T$. Convexity of $p$ requires $q'\ge0$.

Suppose the model is kept for $y\le y_{\max}$, with $p_0=p(y_{\max})$ and $q_0=q(y_{\max})$, and require $p(y)\ge p_{\rm ref}(y)$ for $y_{\max}<y\le y_{\rm end}$, where $p_{\rm ref}$ is the minimum pressure implied by the reference boundary (lattice or pQCD), Eq.~\eqref{eq:lower}. Along the line it reads
\begin{equation}
\begin{aligned}
p_{\rm ref}(y)&=\max_b \ell_b(y),\\
\ell_b(y)&=p_b+\frac{(s_bT+n_{B,b}\muB)^2-w_b^2}{2w_b},
\end{aligned}
\end{equation}
so each boundary point $b$ contributes a parabola in $y$ with slope $\ell_b'(y)=q_b(s_bT+n_{B,b}\muB)/w_b$ and constant curvature $\ell_b''=q_b^2/w_b$, where $q_b$ is $s_b$ or $n_{B,b}$.

Let $\Delta=y-y_{\max}$. Any convex continuation with $q'\le \kappa$ on $(y_{\max},y]$ has $q\le q_0+\kappa\Delta$ and hence
\begin{equation}
p(y)\le p_0+q_0\Delta+\tfrac12 \kappa\Delta^2 .
\end{equation}
Requiring $p\ge p_{\rm ref}$ at every $y$ therefore requires
\begin{equation}
\begin{aligned}
\max q' &\;\ge\; \kappa_{\min}(y_{\max}),\\
\kappa_{\min}(y_{\max})&=\max_{y_{\max}<y\le y_{\rm end}}\frac{2\,[p_{\rm ref}(y)-p_0-q_0\Delta]}{\Delta^2},
\end{aligned}
\label{eq:kmin}
\end{equation}
and the bound is attained by $q$ rising linearly at the rate $\kappa_{\min}$, the smallest-peak continuation.

Because $p_{\rm ref}$ is the maximum of parabolas, Eq.~\eqref{eq:kmin} can be evaluated for each boundary point separately. The parabola $p_0+q_0\Delta+\tfrac12\kappa\Delta^2$ stays above $\ell_b$ with the smallest $\kappa$ when it touches $\ell_b$ with equal value and slope, which gives
\begin{equation}
\begin{aligned}
\kappa_b&=\ell_b''+\frac{[\ell_b'(y_{\max})-q_0]^2}{2\,[p_0-\ell_b(y_{\max})]},\\
\Delta^*_b&=\frac{2\,[p_0-\ell_b(y_{\max})]}{\ell_b'(y_{\max})-q_0},
\end{aligned}
\label{eq:kb}
\end{equation}
for $\ell_b'(y_{\max})>q_0$ and $p_0>\ell_b(y_{\max})$. At the touching point, the density of the continuation is equal to the slope of $\ell_b$. Then $\kappa_{\min}=\max_b \kappa_b$, and the binding point $y^*=y_{\max}+\Delta^*_b$ belongs to the maximizing $b$. If that point would lie beyond $y_{\rm end}$, the condition binds at the end point instead, $y^*=y_{\rm end}$, with $\kappa_{\min}=2[p_{\rm ref}(y_{\rm end})-p_0-q_0\Delta_{\rm end}]/\Delta_{\rm end}^2$. Beyond $y^*$ the continuation is not determined and any convex path that stays above $p_{\rm ref}$ is admissible. We do not require the continuation itself to be causal between $y_{\max}$ and $y^*$, which could only increase the required peak.

As $y_{\max}$ approaches $y_f$, the point where the model itself reaches $p_{\rm ref}$, the denominator $p_0-\ell_b(y_{\max})$ of the most constraining point vanishes. Then $\kappa_b\to\infty$ and $\Delta^*_b\to0$: the continuation collapses onto a discontinuity of the density, $\Delta q=\partial p_{\rm ref}/\partial y-q_{\rm model}$ at $y_f$, i.e.\ a first-order transition. For $y=T$ this is an entropy jump $\Delta s$ with latent heat $T_f\Delta s$; for $y=\muB$ it is a density jump $\Delta n_B$ at $\mu_f$.

For the lattice, we use $y=T$ at $\muB=800$~MeV, the lattice boundary with $\muB/T\le3.5$, and $y_{\rm end}=100$~MeV. For pQCD, we use $y=\muB$ at fixed $T$ and $y_{\rm end}=\mu_b(T)$, the pQCD boundary. In practice the maximum in Eq.~\eqref{eq:kmin} is taken on a grid in $y$ ($0.5$~MeV in $T$, $2$~MeV in $\muB$), which is equivalent to Eq.~\eqref{eq:kb} up to the grid step and includes the end-point case automatically.

Figure~\ref{fig:peak} shows the smallest possible peak as a function of the point up to which the model is used.
For HS(DD2), the peak required by the median lattice realization exceeds the largest $\partial s/\partial T$ in the model at $\muB=800$~MeV for every $T_{\max}>20$~MeV.
For DD2Y$\Delta$, this happens above $T_{\max}\approx55$~MeV.
The 16th--84th percentiles of the lattice realizations correspond to $T_f=67$--$81$~MeV for HS(DD2) and $68$--$92$~MeV for DD2Y$\Delta$.
Against pQCD, the peak required for HS(DD2) exceeds the largest $\chi_2$ in the model above $3.2\,\nsat$ at $T=10$~MeV and $4.2\,\nsat$ at $48$~MeV.
Keeping the model up to $\mu_f$ requires the baryon density to increase from $6.5$ to $20\,\nsat$ at $T=10$~MeV and from $5.4$ to $18\,\nsat$ at $48$~MeV.

\bibliography{refs}
\end{document}